\PassOptionsToPackage{hypertexnames=false}{hyperref}
\documentclass[twocolumn]{aastex701}
\newcommand{\oii}{[O\,{\sc ii}]}
\newcommand{\oiii}{[O\,{\sc iii}]}
\newcommand{\ha}{H$\alpha$}
\newcommand{\hb}{H$\beta$}
\newcommand{\ox}{$O_{32}$}
\newcommand{\sulfurii}{[S\,{\sc ii}]}

\newcommand{\ew}{$W_{\mathrm{[O\,III]}}$}
\newcommand{\um}{$\mu$m}

\makeatletter
\renewcommand{\@keys@name}{\textit{Unified Astronomy Thesaurus concepts:}\/~\mbox{}}
\makeatother

\hypersetup{pdftitle={Oxygen Excitation in Emission-line Galaxies at 1.14 < z < 2.73 with Roman Prism and Grism Spectroscopy}}
\shorttitle{Oxygen Excitation with Roman}
\journalinfo{Preprint}
\begin{document}
\renewcommand{\theHequation}{\arabic{equation}}

\title{Oxygen Excitation in Emission-line Galaxies at $1.14<z<2.73$\\
with Roman Prism and Grism Spectroscopy}

\shortauthors{Jung et al.}
\correspondingauthor{Intae Jung}

\author[0000-0003-1187-4240]{Intae Jung}
\affiliation{Department of Astronomy and Space Science, Chungbuk National University, Cheongju, 28644, Republic of Korea}
\email[show]{ijung@cbnu.ac.kr}

\author[0000-0003-4847-7492]{Yiseul Jeon}
\affiliation{Division of Science Education, Kangwon National University, Chuncheon 24341, Republic of Korea}
\email{yjeonwik@gmail.com}

\author[0009-0001-3758-9440]{Taewan Kim}
\affiliation{Department of Physics and Astronomy, Seoul National University, 1 Gwanak-ro, Gwanak-gu, Seoul 08826, Republic of Korea}
\affiliation{SNU Astronomy Research Center, Seoul National University, Seoul 08826, Republic of Korea}
\email{ktw8517@snu.ac.kr}

\author[0000-0002-9254-144X]{Jubee Sohn}
\affiliation{Department of Physics and Astronomy, Seoul National University, 1 Gwanak-ro, Gwanak-gu, Seoul 08826, Republic of Korea}
\affiliation{SNU Astronomy Research Center, Seoul National University, Seoul 08826, Republic of Korea}
\email{jubee.sohn@snu.ac.kr}

\begin{abstract}
We study oxygen excitation in $\sim$5,600 emission-line galaxies at $1.14<z<2.73$ in the J269+65 commissioning field of the Nancy Grace Roman Space Telescope. Using the P127 prism and G150 grism spectra together, we measure $O_{32}\equiv\mathrm{[O\,III]}/\mathrm{[O\,II]}$ for $\sim$1,500 galaxies with [O\,II] detected at $>3\sigma$. While the grism alone covers both oxygen doublets at $z\gtrsim1.71$, nearly three-quarters of the full sample require the prism for complete [O\,II] coverage. Among galaxies with measured Balmer decrements, dust-corrected $O_{32}$ increases toward lower stellar mass and larger rest-frame H$\beta$ equivalent width. Galaxies with high observed $O_{32}$ show both stronger [O\,III] and weaker [O\,II] relative to H$\beta$. We compare observed $O_{32}$ with [S\,II]/H$\alpha$ in 384 galaxies at $1.14<z<1.81$, of which $\sim$87\% require the prism for full [O\,II] coverage. In the H$\alpha$-normalized composites, [S\,II]/H$\alpha$ decreases from $0.153^{+0.006}_{-0.006}$ for the 326 galaxies with $O_{32}\leq5$ to $0.059^{+0.012}_{-0.011}$ for the 58 galaxies with $O_{32}>5$. The weakness of [O\,II] at high $O_{32}$ thus extends to [S\,II]. These results illustrate the potential of Roman for statistical studies of the ionized interstellar medium in galaxies at cosmic noon.
\end{abstract}


\section{Introduction}
The Sloan Digital Sky Survey (SDSS) established how star formation rates and gas-phase metallicities vary with stellar mass in the local universe \citep{brinchmann04,tremonti04}. Stacking SDSS spectra in bins of stellar mass and star formation rate \citep{andrews13} or oxygen line ratios \citep{curti17} allowed measurements of auroral lines too faint to detect in individual galaxies.

The Nancy Grace Roman Space Telescope (NGRST, hereafter Roman) \citep{perkins24} extends this approach to cosmic noon with wide-field slitless spectroscopy of rest-frame optical emission lines. During commissioning, Roman repeatedly observed J269+65 near the north ecliptic pole. The Wide Field Instrument (WFI) \citep{schlieder24} obtained direct images of the field and slitless spectra with both the P127 prism and the G150 grism. The first commissioning data became public on \href{https://archive.stsci.edu/blog/2026/12-Dec/roman-release.html}{2026 December 8}, while the in-flight wavelength and sensitivity calibrations were still being refined \citep{rdox}.

The prism and grism together extend the redshift range over which we can measure both \oii\ and \oiii. RomanXYZ measured the \oiii/\oii\ ratio (\ox) with the G150 grism alone at $1.76<z<2.77$ \citep{zhu26}. At $z\sim1.5$, G150 misses the \oii\ $\lambda\lambda3726,3729$ doublet yet separates \hb\ from \oiii\ $\lambda\lambda4959,5007$ and covers both \ha\ and \sulfurii\ $\lambda\lambda6716,6731$. P127 covers the missing \oii\ doublet at 0.93~\um.

The oxygen line ratio \ox, a commonly used measure of nebular excitation, is defined as
\begin{equation}
 O_{32}\equiv
 \frac{F(\mathrm{[O\,III]}\,\lambda\lambda4959,5007)}{F(\mathrm{[O\,II]}\,\lambda\lambda3726,3729)} .
 \label{eq:o32}
\end{equation}
Here $F$ denotes the integrated line flux, summed over both components when two wavelengths are given. High \ox\ suggests a high ionization parameter, although the shape of the ionizing spectrum, the oxygen abundance, and the extent of the O$^+$ zone also affect the ratio \citep{kew02,nak14,kew19}. Slitless spectra from CLEAR (HST) and NGDEEP (JWST) show higher \ox\ at lower stellar masses \citep{papovich22,shen25}. Large \ox\ values often accompany large rest-frame equivalent widths (EWs) of \oiii\ at $z\sim1$--3 \citep{tang19}. The five nearby compact galaxies with $O_{32}>20$ in the HST study of \citet{jung25} all have \hb\ EWs above 200~\AA.

A high \ox\ can result from stronger \oiii/\hb, weaker \oii/\hb, or both. The \sulfurii\ doublet traces emission from another singly ionized species. Its strength relative to \ha\ can therefore test whether the weakness of \oii\ extends to other low-ionization lines. This ratio is defined as
\begin{equation}
 S_2\equiv\frac{F(\mathrm{[S\,II]}\,\lambda\lambda6716,6731)}{F(\mathrm{H}\alpha)} .
 \label{eq:s2}
\end{equation}
At $z=1.5$, measuring both ratios in the same galaxies requires wavelength coverage from \oii\ at 0.93~\um\ to \sulfurii\ at 1.68~\um. In the MOSFIRE Deep Evolution Field (MOSDEF) survey, \citet{shapley19} selected 211 galaxies at $1.3\leq z\leq1.7$ with \ha\ detections and coverage of \sulfurii. Few of these galaxies had \oii\ coverage, and only eight had individual detections of \oii, \hb, \oiii, and \ha.

The WFC3 Infrared Spectroscopic Parallel survey (WISP) used the HST G102 and G141 grisms to cover \oii\ through \sulfurii\ in 203 galaxies at $1.27<z<1.45$. The composite of the 102 lower-mass galaxies showed higher \ox\ and lower $S_2$ than that of the 101 higher-mass galaxies \citep{battisti24}. In CLEAR, \citet{papovich22} selected 196 galaxies with coverage of both oxygen doublets at $1.1<z<2.3$ and stacked the spectra of 63 of them in two bins of ionization parameter. Only galaxies at $z\lesssim1.5$ could contribute to \sulfurii\ in those composites.

\begin{figure*}[!t]
\centering
\includegraphics[width=.925\textwidth]{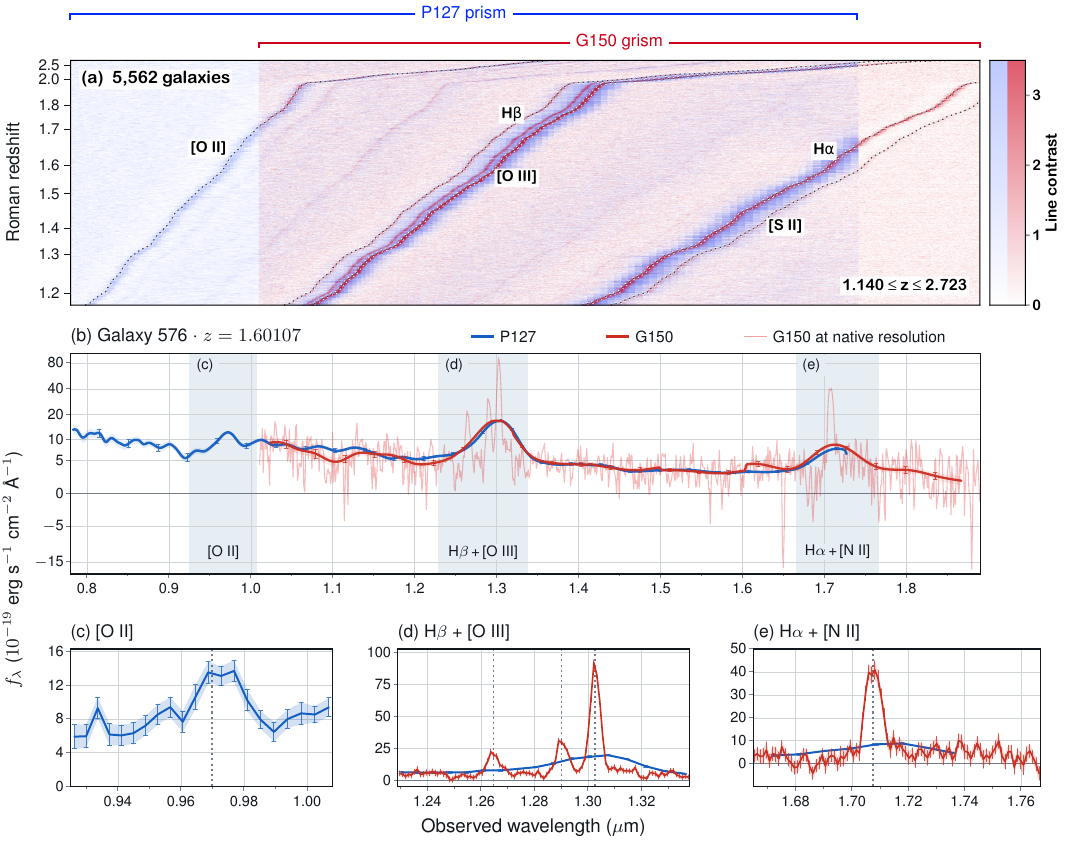}
\caption{(a) P127 (blue) and G150 (red) spectra of 5,562 emission-line galaxies ordered by redshift. Equal vertical intervals contain equal numbers of galaxies. The color scale shows the positive continuum-subtracted signal standardized at each wavelength and clipped at 3.5. Dotted curves mark the expected line positions. (b) An example galaxy at $z=1.60107$ (Galaxy 576). Thick curves show the two spectra at matched resolution. The thin red curve shows G150 at native resolution (1.1~nm bins). Panels (c)--(e) show the shaded regions at native resolution around \oii, \hb\ and \oiii, and \ha\ and [N\,{\sc ii}], respectively. For display only, we matched the continua over 1.05--1.69~\um\ and normalized them to the photometry, applying additional factors of 1.101 (P127) and 1.012 (G150) in (b)--(e). Bands and bars show $1\sigma$ statistical uncertainties.}
\label{fig:spec}
\end{figure*}

The combined Roman spectra cover \oii\ through \sulfurii\ at $1.14<z<1.81$ in our sample (Figure~\ref{fig:spec}a). P127 extends \oii\ coverage blueward of the nominal 1.0~\um\ limit of JWST/NIRISS in NGDEEP, and G150 extends \sulfurii\ coverage beyond the 1.70~\um\ limit of HST/WFC3 in CLEAR \citep{papovich22,shen25}.

In this case study, we examine how \ox\ varies with stellar mass, star formation rate, and emission-line EW. We stack G150 spectra in bins of observed \ox\ to measure $S_2$ without requiring individual \sulfurii\ detections. We repeat the comparison after matching the galaxies in stellar mass, redshift, and $R_3\equiv\log_{10}[F(\mathrm{[O\,III]}\,\lambda5007)/F(\mathrm{H}\beta)]$.

Section~\ref{sec:data} describes the observations and analysis. We examine the dependence of \ox\ on galaxy properties in Section~\ref{sec:oxygen}, compare oxygen and sulfur emission in Section~\ref{sec:sulfur}, and summarize and discuss our findings in Section~\ref{sec:discussion}.

We adopt the Planck 2018 cosmology \citep{planck20} and a Chabrier initial mass function for the stellar masses \citep{chabrier}. Unless specified, we use base-ten logarithms, air wavelengths for line names, and vacuum wavelengths for fitting. All magnitudes in this work are quoted in the AB system \citep{oke83}. We report $1\sigma$ uncertainties. For resampled quantities, the upper and lower errors are the distances from the estimate to the 84th and 16th percentiles, respectively.

\section{Data and Analysis}\label{sec:data}
\subsection{Roman Prism and Grism Spectroscopy}\label{sec:reduction}

We developed a custom pipeline to extract spectra from individual Level~2 exposures of J269+65 obtained from the Mikulski Archive for Space Telescopes (\href{https://mast.stsci.edu/}{MAST}). We predicted the P127 and G150 traces with the public Grism--Prism Data Processing System (GDPS) optical model code \citep[v1.0.0,][]{mehta26}. As in 3D-HST \citep{mom16} and \texttt{Grizli} \citep{brammer19}, we modeled overlapping spectra using the source morphologies in the direct images. These images also provided the spatial profiles for weighted extraction \citep{horne86}. \citet{sun23} used similar weighting for JWST/NIRCam slitless spectra, with Gaussian profiles fitted to the line emission.

The P127 and G150 observations used here span 2026 October 1--December 17 and October 14--December 14, respectively. We used 0.78--1.74~\um\ for P127 and 1.01--1.89~\um\ for G150 \citep{bray24,eegholm25}. The observatory and WFI commissioning observations are described by J.~W. Kruk et al. and J.~E. Schlieder, M.~J. Rizzo, et al. (both 2026, in preparation). M.~J. Rizzo et al. (2026, in preparation) describe the WFI Relative Calibration System.

\textit{Direct imaging.} We used the WFI Level~4 (L4) prompt catalogs and segmentation maps to locate sources for spectral extraction. For each filter, \href{https://github.com/spacetelescope/romancal/tree/1.2.0}{\texttt{romancal} v1.2.0} detects sources on the background-subtracted Level~3 mosaic of a single visit using Gaussian filters of different widths and deblends overlapping detections. The detection parameters were tuned on prelaunch simulations \citep{rdox}.

We adopted one reference map per sky cell, using F146 where available and F158 elsewhere. We kept the existing maps in the central field and otherwise chose the largest catalog file in the preferred band. The imaging depth and coverage therefore vary across the field. To avoid extracting the same source twice, we treated catalog entries within $0\farcs25$ as possible duplicates. We selected one entry, favoring an entry with an available segmentation map so that we could use its measured light distribution for extraction.

\textit{Trace calibration.} We projected the catalog positions onto each detector using the pointing, roll angle, and first-order WFI optical model.\footnote{We used the 2026 December 14 G150 optical model and sensitivity from \href{https://github.com/RomanSpaceTelescope/GDPS_optical_model}{GDPS}. For P127 we used the optical model \texttt{ctx0001} and sensitivity \texttt{0001} from \href{https://roman-crds.stsci.edu/}{Roman CRDS} (both listed in \texttt{roman\_0105.pmap}).} For both dispersers, we measured the offsets perpendicular to the predicted traces of Gaia DR4 stars after propagating their positions to the epoch of each exposure \citep{gaia26}. We selected stars with $14.2\leq G\leq20.2$ for G150 and $17.8\leq G\leq20.2$ for P127. For both modes we required well-constrained astrometry (renormalized unit weight error $<1.4$, where values near unity indicate a good astrometric fit) and trace signal-to-noise ratio (S/N) $\geq6$. We fitted the offsets as a plane in detector coordinates using a median of 25 stars per P127 image and 29 per G150 image. Using the first successful fit per detector image, we measured the rms residual for the quarter of stars reserved for validation. The median rms fell from 2.38 to 0.14 pixel for P127 and from 0.17 to 0.11 pixel for G150 relative to a common shift alone. Too few usable Gaia stars prevented a fit in at least one batch for 131 detector images. We used the remaining exposures in each batch.

Along the dispersion direction, we corrected the P127 wavelength solution using both ends of the prism response, adapting the approach of \citet{villar26}. We fitted the blue and red edges of stellar spectra using the detector response template near 0.758 and 1.814~\um, respectively. We fitted the two offsets as functions of detector position and interpolated between them along each trace. For G150 we used the GDPS wavelength solution without an additional shift.

\textit{Extraction.} All galaxies in the parent sample have a segmentation map in either F146 or F158. We normalized the positive pixel values in each segment to unit sum and projected the resulting profiles along the target and neighbor traces in each exposure. We fitted the local background and the dispersed light from neighboring sources, allowing for both smooth continua and localized emission. At each wavelength, we fitted the projected image of the target to the pixels across its trace. We held the shape of this profile fixed and fitted its normalization independently in each detector row. The resulting count rates, one per row, form the one-dimensional spectrum. We checked for residual contamination outside the target profile.

\textit{Calibration and combination.} We converted count rates to flux densities using the wavelength interval per detector row and the wavelength-dependent sensitivity curves supplied with the Roman calibration files (ABSFLUX). For P127 we used the preflight CRDS response with a detector gain correction. For G150 we used the in-flight response that the GDPS team derived from the CALSPEC standard GRW$+70^\circ$5824 \citep{mehta26}. To limit noise amplification at the band edges, we excluded wavelengths where the response fell below 3\% of its peak. For each disperser, we combined exposures within $2^\circ$ of one another in position angle (PA), rebinning by fractional overlap onto 1.1~nm bins for G150 and 2.2--9.3~nm bins for P127.

To check the absolute flux scale, we compared synthetic photometry from each spectrum, including emission lines, with Roman L4 Kron photometry. We used F158 for G150 and the F106 comparison to predict the F129 correction for P127. For each galaxy we derived a separate normalization for each disperser. The same factor multiplied the flux densities and their uncertainties at every wavelength and PA, preserving the spectral shape. Where the photometry could not constrain this factor, we adopted unity and kept the ABSFLUX scale. We measured lines and local continua at the native resolution of each disperser.

We corrected line fluxes and errors for Galactic extinction using \citet{sfd98}, \citet{ccm89}, and \citet{od94} with $R_V=3.1$. The median foreground $E(B-V)$ is 0.041~mag. We use observed \ox\ for ratios corrected for Galactic extinction alone. Our fiducial measurements use G150 \oiii\ and P127 \oii\ on their respective photometric scales. We compare P127 and G150 measurements of the \oii\ doublet flux and the continuum near \oiii\ $\lambda5007$ in Appendix~\ref{app:scale}.

\subsection{Grism Redshifts and the Parent Sample}\label{sec:sample}

Of the 667,948 sources in the input catalog, 662,311 have spectra in both modes. We started with these sources. We determined redshifts from G150 alone. At these redshifts we measured \oii\ with P127 and \oiii\ with G150. We selected the parent sample in four steps.

\begin{enumerate}
\item Identify possible redshifts. We searched for emission peaks with a matched filter. We tested each possible identification by searching for companion lines at the predicted wavelengths, as in SAPPHIRES \citep{sun25} and RomanXYZ \citep{zhu26}.

\item Compare the line patterns. At each trial redshift, we placed all lines covered by G150 at their predicted wavelengths, including companions with no detected peak. We minimized $\chi^2$ across all PAs by varying the line fluxes and fitting a separate continuum to each spectrum. We allowed each line flux to be positive or zero. For each line, we defined the profile S/N as the square root of the increase in $\chi^2$ when we removed its template and refitted the other lines at fixed redshift. We ranked the trial redshifts using up to four independent line groups, most commonly \oii, \hb, \oiii, and \ha. To limit the influence of a single bright feature, we gave the highest-scoring group one-third of its original weight. We used no photometric or external spectroscopic redshift priors.

\item Require independent features. At the highest-ranked redshift, we required a profile S/N $\geq4$ ($\Delta\chi^2\geq16$) for each of two independent line groups in the joint G150 fit. We counted features separately only if their centers were at least one local FWHM apart, using the broader profile. Each oxygen doublet counted once. We grouped \ha, [N\,{\sc ii}], and \sulfurii\ together and counted \hb\ separately. When both \oiii\ and \ha\ met this threshold, we accepted the redshift regardless of the score difference between solutions. For galaxies without this pair, we required \oiii\ and \oii\ in G150 at the same $4\sigma$ threshold. For this second pair, we also required a well-constrained redshift within the fitting grid and a clear lead in the ranking over both single-line and alternative redshift solutions.

\item Select galaxies for the oxygen analysis. We fitted \oii\ in P127, G150, or both, depending on the wavelength coverage. For a uniform \ox\ measurement, we required usable fits to \oii\ in P127 and \oiii\ $\lambda5007$ in G150 (Section~\ref{sec:lines}) and a $\geq4\sigma$ detection of the latter. We imposed no detection threshold on the P127 \oii\ flux. We excluded sources within $0\farcs35$ of a star in our Gaia reference list and sources classified as stars in secure DESI spectra \citep{desi26,gaia26}. We excluded likely active galactic nuclei (AGNs) using the \href{https://data.desi.lbl.gov/doc/releases/dr1/vac/agngal/}{DESI DR1 AGN/Galaxy Classification catalog} (S.~Juneau et al., in preparation), \citet{ma26}, and the \citet{kewley13} emission-line diagnostic. To limit blending with [Ne\,{\sc iii}] $\lambda3869$, we excluded spectra with a predicted rest-frame P127 FWHM of $\geq145$~\AA\ at \oii.
\end{enumerate}

The resulting sample contains 5,562 emission-line galaxies at $1.14<z<2.73$ (Figure~\ref{fig:spec}a). In G150, we identified 5,051 of these galaxies from \oiii\ and \ha, and an additional 511 from \oiii\ and \oii. Some AGNs may remain because 5,218 galaxies (94\%) have neither a secure DESI AGN/Galaxy classification nor a usable four-line diagnostic. Neither of the two possible stellar counterparts in Gaia DR3 \citep{gaia23} enters the sulfur sample.

We matched our galaxies to the Euclid and DESI spectroscopic catalogs within $0\farcs35$ and $0\farcs5$, respectively \citep{desi26,euSPE}. We find $|z_{\rm G150}-z_{\rm ext}|/(1+z_{\rm ext})\leq0.005$ for 1,865 of 1,922 Euclid matches and 214 of 220 DESI matches. We retained all 63 discrepant galaxies, none of which has a measured $O_{32}>5$.

\subsection{Emission-line Fluxes}\label{sec:lines}

At the G150 redshift we fitted all PAs of each disperser simultaneously. We integrated each Gaussian line profile over the wavelength bins. At each PA we added the instrumental width, the projected source size in excess of the point-spread function, and the wavelength uncertainty in quadrature. Thus a galaxy more extended along the dispersion axis has a broader line. For galaxy 576 (Figure~\ref{fig:spec}c--e), P127 covers \oii\ at 0.970~\um, blueward of G150. G150 separates \hb\ and the two \oiii\ lines and also covers \ha\ at 1.708~\um.

We masked bins where severe overlap or excess neighbor-model noise affected $\geq80\%$ of the extraction weight. We used a local linear continuum for the Balmer and \oiii\ lines and fixed $F(\mathrm{[O\,III]}\,\lambda5007)/F(\mathrm{[O\,III]}\,\lambda4959)=2.98$ \citep{storey00}. We fitted \ha\ and [N\,{\sc ii}] simultaneously with independent amplitudes and fixed the flux ratio of [N\,{\sc ii}] $\lambda6584$ to [N\,{\sc ii}] $\lambda6548$ at 2.96.

For flux measurements we required at least 80\% coverage of the modeled line profile and reduced chi-squared $\chi_\nu^2<5$. We allowed signed line fluxes and defined the detection significance as the fitted integrated flux divided by its $1\sigma$ uncertainty. For EWs, we required a detection of the line in question at $\geq3\sigma$ for \hb, $\geq4\sigma$ for \oiii\ $\lambda5007$, or $\geq5\sigma$ for \ha. We used the same Balmer line thresholds for the decrement.

The Balmer edge lies only 80~\AA\ blueward of \oii. To account for stellar absorption and nebular continuum emission, we fitted the rest-frame 3520--3940~\AA\ interval with nonnegative contributions from 3 and 500~Myr stellar populations and a nebular continuum. We used the Flexible Stellar Population Synthesis code (FSPS) \citep{fsps,byler} at $\log(Z/Z_\odot)=-0.7$ and $\log U=-2$, removed nebular lines, and smoothed the templates to the local resolution. We modeled the unresolved \oii\ doublet with equal fluxes at vacuum wavelengths of 3727.09 and 3729.88~\AA. For \oii\ we allowed the instrumental width to vary by up to 20\% with a Gaussian prior centered on its nominal value ($\sigma=10\%$). We included a local continuum slope and fitted [Ne\,{\sc iii}] where covered. We report \ox\ for \oii\ detections above $3\sigma$. For 4,017 galaxies with weaker \oii, we report one-sided $1\sigma$ lower limits on \ox\ (Table~\ref{tab:samples}).

We define the rest-frame equivalent width as
\begin{equation}
 \mathrm{EW}=\frac{F_{\mathrm{line}}}{f_{\mathrm{cont}}(1+z)} ,
 \label{eq:ewroman}
\end{equation}
where $F_{\mathrm{line}}$ and $f_{\mathrm{cont}}$ are the line flux and local continuum flux density per observed \AA. We write $W_{\mathrm{H}\beta}$, $W_{\mathrm{H}\alpha}$, and \ew\ for the rest-frame EWs of \hb, \ha, and \oiii\ $\lambda5007$, respectively. We measured EWs when the continuum was detected at $\geq3\sigma$. For continuum nondetections we derived $1\sigma$ EW lower limits where possible, accounting for the line--continuum covariance (Table~\ref{tab:samples}).

\begin{figure*}[!t]
\centering
\includegraphics[width=.855\textwidth]{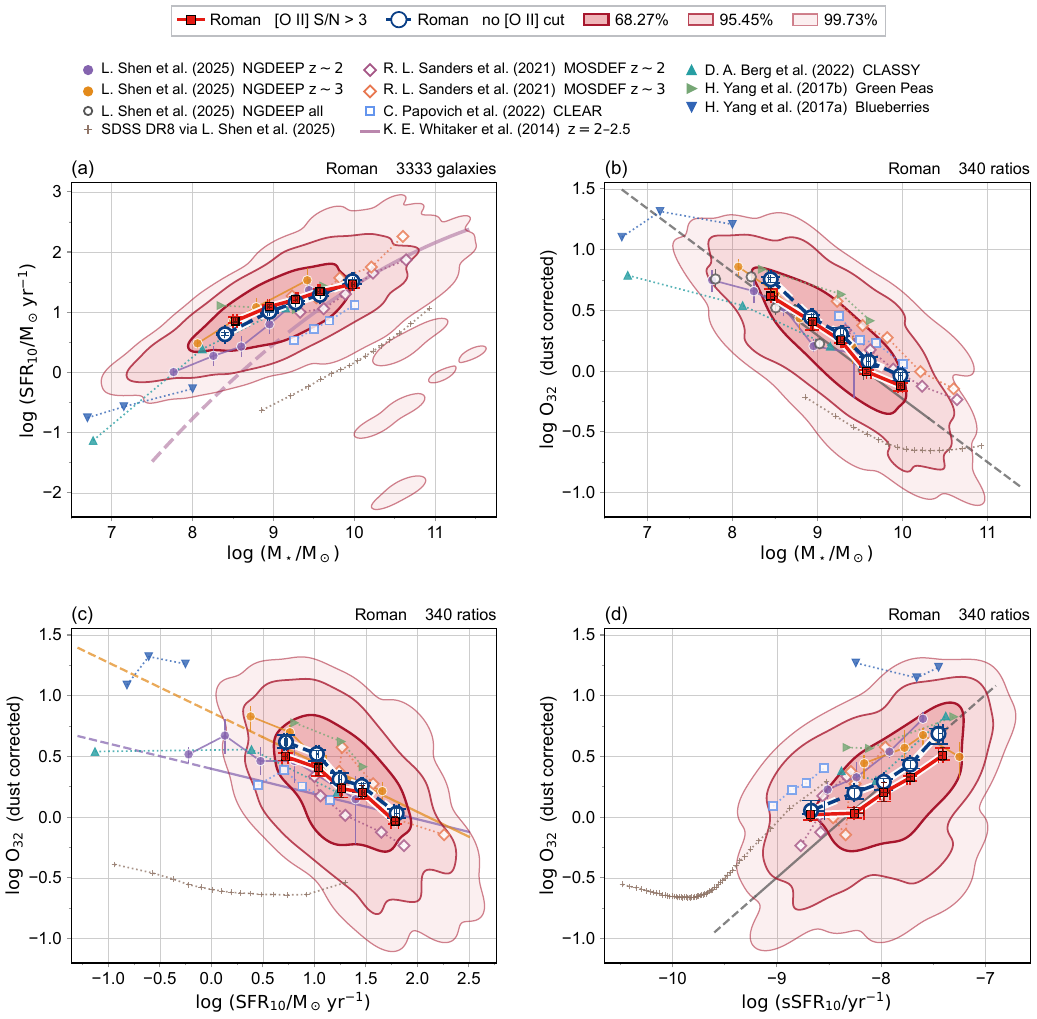}
\caption{(a) $\mathrm{SFR}_{10}$ versus stellar mass. Contours show the 3,333 Roman galaxies with reliable SED fits. (b)--(d) Dust-corrected \ox\ versus stellar mass, $\mathrm{SFR}_{10}$, and $\mathrm{sSFR}_{10}$, respectively. Here the contours show the 340 galaxies in panel (a) with measured Balmer decrements and detected \oii. Contour levels correspond to the enclosed fractions of a one-dimensional Gaussian at $1\sigma$, $2\sigma$, and $3\sigma$. Red squares and open blue circles show binned trends with and without the \oii\ S/N $>3$ cut, respectively (Table~\ref{tab:samples}). We digitized the NGDEEP measurements and comparison samples from the right panels of Figures~3--6 of \citet{shen25}. These include CLEAR \citep{papovich22}, MOSDEF \citep{sanders21}, SDSS DR8 \citep{kauffmann03,brinchmann04,tremonti04,aihara11}, CLASSY \citep{berg22}, Green Peas \citep{yang17b}, and Blueberries \citep{yang17a}. The Blueberry ratios are uncorrected for internal dust attenuation.}
\label{fig:sed}
\end{figure*}

\subsection{Stellar Populations and Nebular Attenuation}\label{sec:sed}

\textit{Stellar populations.} We fitted spectral energy distributions (SEDs) at the grism redshifts using up to seven Roman bands (F062, F087, F106, F129, F146, F158, and F184) and eight bands from Euclid DR1 MER counterparts within $0\farcs20$ (VIS, $YJH$, and Subaru/Hyper Suprime-Cam $gr_2i_2z$) \citep{hsc18,euMER}. The number of available bands varies across the field. We subtracted the measured emission-line contributions through each filter and discarded bands dominated by lines. We kept the photometry and line subtraction on the observed flux scale, applying Galactic transmission once to the redshifted models before filter integration.

\looseness=1 We used FSPS stellar and nebular continua with $\log(Z/Z_\odot)=-0.7,-0.3$, and 0, constant or delayed star formation histories ($\tau=0.3$ and 1~Gyr), and $A_V=0$--2.4~mag \citep{calzetti}. Ages ranged from 10~Myr to the smaller of 3.75~Gyr and the cosmic age. We added a 10\% photometric error floor in quadrature and propagated the line flux errors. To allow for a mismatch between the spectroscopic and photometric flux scales, we assumed a 25\% uncertainty in the normalization of the subtracted line flux, common to all bands of a given galaxy. We report likelihood-weighted medians for stellar mass (including remnants), $E(B-V)_\star=A_V/4.05$, the star formation rate averaged over the last 10~Myr ($\mathrm{SFR}_{10}$), and $\mathrm{sSFR}_{10}=\mathrm{SFR}_{10}/M_\star$. We classified an SED fit as reliable if it had at least five usable bands, at least three $\geq3\sigma$ detections spanning rest wavelengths below 4000 and above 5500~\AA, $\chi^2_{\min}/N_{\rm band}\leq3$, and a central 68\% mass interval within the grid and no wider than 1~dex. Of the 3,333 galaxies that pass these cuts, 920 have detected \oii.

\textit{Nebular attenuation.} We measured the Balmer decrement $D=F(\mathrm{H}\alpha)/F(\mathrm{H}\beta)$ from the foreground-corrected spectra. We adopted an intrinsic \ha/\hb\ ratio of 2.86 for Case B recombination at $T_e=10^4$~K and $n_e=100$~cm$^{-3}$ \citep{hummer87}. Of the 923 galaxies that passed both Balmer line cuts, 902 passed both quality cuts (Table~\ref{tab:samples}). Neither $F(\mathrm{H}\alpha)-2.86F(\mathrm{H}\beta)$ nor the fitted [N\,{\sc ii}] flux could fall more than $3\sigma$ below zero.

With the \citet{ccm89} extinction curve $k_\lambda$ and $R_V=3.1$, \mbox{the color excess is}
\begin{equation}
 E(B-V)_{\rm gas}=\max\left[0,\frac{2.5\log(D/2.86)}{k_{\rm H\beta}-k_{\rm H\alpha}}\right].
\end{equation}
For the retained galaxies with $D<2.86$ we set the color excess to zero \citep[e.g.,][]{zou24}. For the dust correction, we multiply each line flux by $10^{0.4k_\lambda E(B-V)_{\rm gas}}$ at its rest wavelength.

For individual line ratios, we propagated the line uncertainties through the dust correction using 4,000 Gaussian draws per galaxy. We included the covariance between \oiii\ $\lambda5007$ and \hb\ and required positive fluxes for the summed \oii\ doublet, \oiii\ $\lambda5007$, \ha, and \hb\ in each accepted draw.

\subsection{The Sulfur Sample and Composite Spectra}\label{sec:coadd}

Of the 902 galaxies with measured Balmer decrements, 838 have usable G150 spectra around \sulfurii. We required an \oii\ detection above $3\sigma$ but imposed no detection threshold on \sulfurii. This leaves 384 galaxies at $1.14<z<1.81$ (median $z=1.48$) for the composites.

We shifted each G150 spectrum to the rest frame, multiplied $f_\lambda$ by $1+z$, and normalized it by the galaxy's deblended \ha\ flux before subtracting a linear continuum. We combined the available PAs of each galaxy with inverse-variance weights. At each wavelength we gave equal weight to every galaxy with valid data. We fitted \ha, [N\,{\sc ii}], He\,{\sc i}, and \sulfurii\ simultaneously, assigning equal flux to the two \sulfurii\ components to estimate their sum. We divided this sum by the \ha\ flux from the same fit to obtain $S_2$.

We first constructed five composites in bins of observed \ox\ (Figure~\ref{fig:sulfurstack}). We then combined the individual spectra of the 326 galaxies in the first four bins into a single composite for comparison with the 58 galaxies in the highest bin ($O_{32}>5$). To assess the role of stellar mass, redshift, and $R_3$, we restricted the matching to the 317 of these 384 galaxies with reliable SED fits. We matched galaxies with $O_{32}>5$ to those with $O_{32}\leq5$ at similar mass, redshift, and $R_3$. Each pair had to satisfy $|\Delta\log M_\star|\leq0.20$ dex, $|\Delta z|\leq0.10$, and $|\Delta R_3|\leq0.10$ dex. We first maximized the number of pairs without reusing galaxies, then minimized the sum of squared differences in units of these tolerances. This gave 28 pairs (Figure~\ref{fig:sulfurcontrol}b). We estimated uncertainties by resampling sky tiles with replacement 5,000 times, keeping galaxies in a tile together \citep{efron79}. For the difference in $S_2$ between matched groups, we repeated the matching in each resample.

\section{Oxygen Excitation in Emission-line Galaxies}\label{sec:oxygen}
\begin{figure*}[!t]
\centering
\includegraphics[width=.97\textwidth]{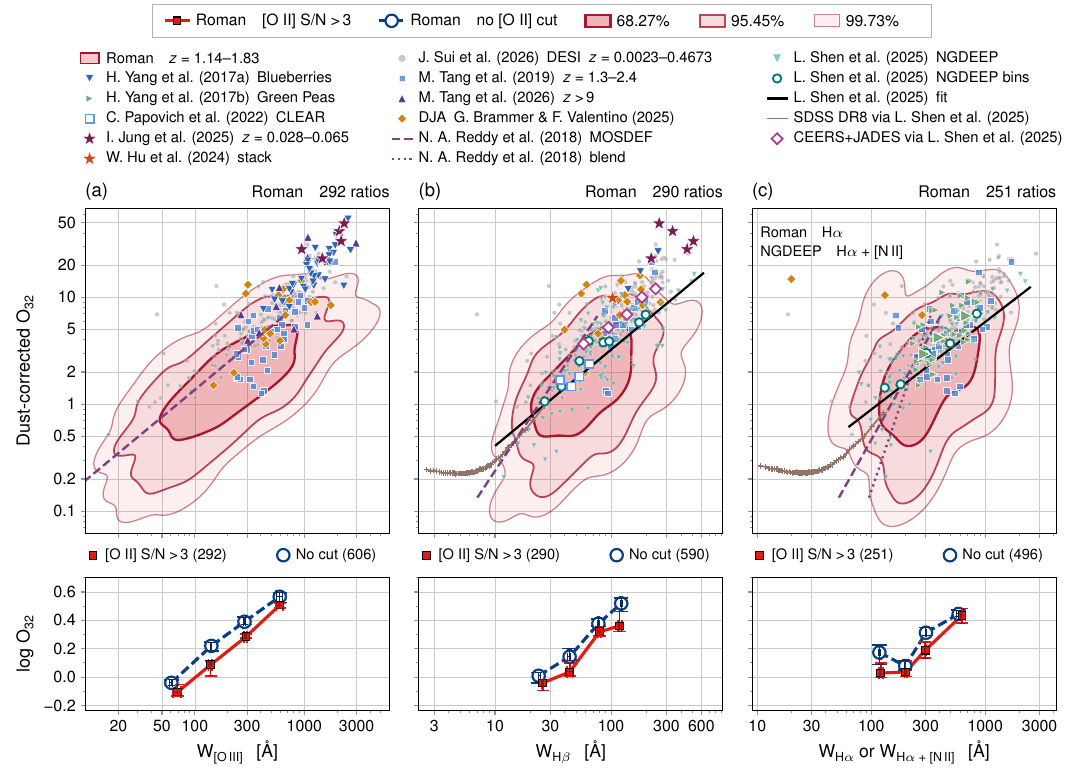}
\caption{Dust-corrected \ox\ versus rest-frame (a) \ew, (b) $W_{\mathrm{H}\beta}$, and (c) $W_{\mathrm{H}\alpha}$. In the upper panels, contours show Roman galaxies with \oii\ S/N $>3$ at the levels used in Figure~\ref{fig:sed}. The lower panels compare the binned Roman trends with (red squares) and without (open blue circles) this cut. For the Blueberries \citep{yang17a}, individual \ox\ values in (a) and medians in (b) are uncorrected for internal dust attenuation. Small and large green triangles in (c) show individual Green Peas and their medians \citep{yang17b}. We took these medians, NGDEEP, CLEAR \citep{papovich22}, SDSS \citep{kauffmann03,brinchmann04,tremonti04,aihara11}, the CEERS+JADES prism medians, and the \citet{hu24} stack from Figure~7 of \citet{shen25}. Other comparisons use MOSDEF \citep{reddy18}, DESI \citep{desi26,sui26}, DJA \citep{dja,graaff,heintz,valentino}, \citet{tang19,tang26}, and the \citet{izotov17} galaxies from \citet{jung25}. For MOSDEF, we added 0.126 dex to the log ratio of \oiii\ $\lambda5007$ to the \oii\ doublet and converted the \oiii\ doublet EW to \ew\ assuming a constant continuum.}
\label{fig:ew}
\end{figure*}

The oxygen measurements span $1.14<z<2.73$. The comparisons of dust-corrected \ox\ with stellar properties and EWs (Figures~\ref{fig:sed}b--d and \ref{fig:ew}) use galaxies at $1.14<z<1.83$ with measured Balmer decrements. This restriction reflects the need to measure both \ha\ and \hb\ in G150. We use observed \ox\ for the full redshift range and for the comparison with $S_2$ in Section~\ref{sec:sulfur}. Table~\ref{tab:samples} in Appendix~\ref{app:cross} lists the samples used in each comparison.

To retain negative \oii\ fluxes in Figures~\ref{fig:sed}b--d and \ref{fig:ew}, we invert the median dust-corrected \oii/\oiii\ ratio in each bin. We rank galaxies by decreasing \oii/\oiii\ for the Spearman tests.

\subsection{Stellar Mass and Star Formation Rate}\label{sec:results}

We first examine how \ox\ varies with stellar mass and star formation rate and ask whether galaxies of similar mass show higher excitation at higher specific SFR. Figure~\ref{fig:sed}a compares the Roman galaxies with reliable SED fits to the star-forming sequence at $2<z<2.5$ from \citet{whit14}. For the full SED sample of 3,333 galaxies (blue trend), the median $\mathrm{SFR}_{10}$ rises from 4 to 33~$M_\odot\,\mathrm{yr}^{-1}$ as the median $\log(M_\star/M_\odot)$ increases from 8.40 to 9.98, indicating higher specific SFRs at lower stellar masses. The Roman sample overlaps the NGDEEP galaxies of \citet{shen25} in this plane.

Of the three quantities in Figure~\ref{fig:sed}b--d, stellar mass correlates most strongly with \ox. The higher \ox\ at lower stellar mass could reflect lower gas-phase abundances, harder ionizing spectra, or higher ionization parameters \citep{steidel14,kew19,sanders21,papovich22}. For the 340 galaxies with reliable SED fits, a measured Balmer decrement, and detected \oii, the red squares in panel (b) show a decline in median \ox\ from 4.15 to 0.76 between $\log(M_\star/M_\odot)=8.45$ and 9.98. The Spearman coefficient is $-0.78$ with the \oii\ cut and $-0.66$ without it. Over the stellar mass range in common, the Roman measurements closely follow the declining \ox--mass relation found by \citet{shen25} in NGDEEP.

Median \ox\ decreases from 3.16 to 0.92 across the SFR bins (Figure~\ref{fig:sed}c) but increases from 1.05 to 3.22 across the specific SFR bins (panel d). Among these 340 galaxies with detected \oii, those with higher specific SFRs generally have higher \ox\ (Spearman $\rho=+0.52$). Lower-mass galaxies tend to have higher values of both quantities. At a given stellar mass, we find little evidence that galaxies forming stars more rapidly have higher \ox\ (partial Spearman $\rho=-0.054^{+0.055}_{-0.052}$ from tile resampling).

\subsection{Emission-line Equivalent Widths}\label{sec:ew}

We next test whether the Roman spectra recover the increase in \ox\ with rest-frame EW seen in earlier surveys \citep{reddy18,tang19,shen25}. We compare \ox\ with \ew, $W_{\mathrm{H}\beta}$, and $W_{\mathrm{H}\alpha}$.

Figure~\ref{fig:ew}a shows the strongest correlation. Median dust-corrected \ox\ rises from 0.78 to 3.22 as \ew\ increases from 69 to 597~\AA. The Spearman coefficient is 0.76 for the 292 \oii\ detections and 0.59 for all 606 galaxies with a measured EW and Balmer decrement.

In Figure~\ref{fig:ew}b the trend persists for $W_{\mathrm{H}\beta}$ ($\rho=0.55$ with the \oii\ cut and 0.47 without it). The Roman galaxies overlap the HST/CLEAR and JWST/NGDEEP samples in this plane and follow the same overall trend of increasing \ox\ with $W_{\mathrm{H}\beta}$ \citep{papovich22,shen25}.

The trend is weaker for $W_{\mathrm{H}\alpha}$ (Figure~\ref{fig:ew}c) but remains positive with and without the \oii\ cut ($\rho=0.46$ and 0.31, respectively). For the \oii\ detections, the first two bins have similar median \ox. From the second to the last bin, median \ox\ rises from 1.09 to 2.73 as $W_{\mathrm{H}\alpha}$ increases from 201 to 625~\AA.

Why does \ox\ increase with $W_{\mathrm{H}\beta}$ yet depend little on specific SFR at fixed stellar mass (Figure~\ref{fig:sed}d)? In CLEAR, \citet{papovich22} used $W_{\mathrm{H}\beta}$ as a proxy for specific SFR at fixed mass. \citet{shen25} found smaller offsets of CLEAR and SDSS from NGDEEP in the \ox--$W_{\mathrm{H}\beta}$ relation than in the \ox--specific SFR relation. For the 248 \oii\ detections common to Figures~\ref{fig:sed}d and \ref{fig:ew}b, we controlled for both stellar mass and redshift. The partial Spearman coefficients for dust-corrected \ox\ are $0.320^{+0.057}_{-0.066}$ for $W_{\mathrm{H}\beta}$ and $-0.033^{+0.063}_{-0.056}$ for $\mathrm{sSFR}_{10}$, from 5,000 tile resamples. Since \hb\ also enters the Balmer decrement, we repeated the test with observed \ox. The correlation with $W_{\mathrm{H}\beta}$ weakens but persists ($\rho=0.221^{+0.067}_{-0.078}$). The \hb\ emission directly traces the ionizing radiation from short-lived massive stars, and $W_{\mathrm{H}\beta}$ measures this emission relative to the optical continuum. However, our estimates of $\mathrm{sSFR}_{10}$ depend on the star formation histories and attenuation assumed in the SED fits. These uncertainties may weaken the observed correlation with \ox.

\section{Oxygen Excitation and [S II]/\texorpdfstring{H$\alpha$}{H-alpha}}\label{sec:sulfur}

\begin{figure*}[!htbp]
\centering
\includegraphics[width=.92\textwidth]{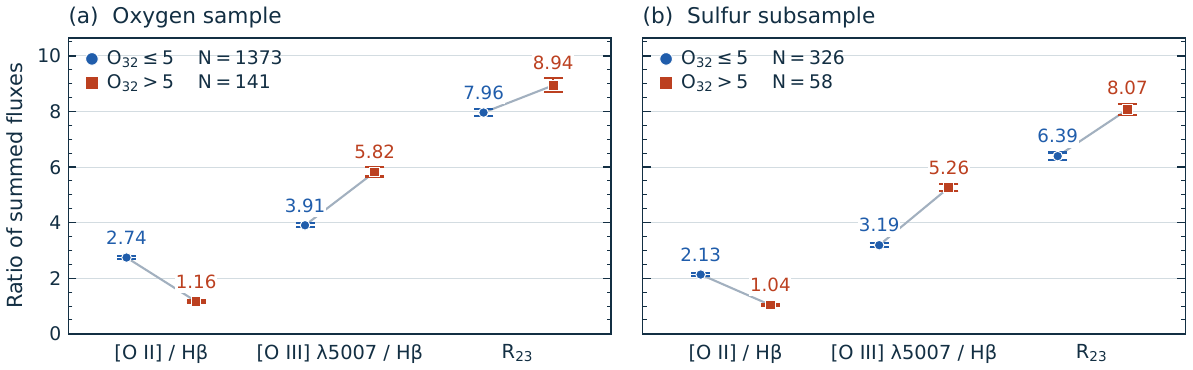}
\caption{Ratios of summed line fluxes for galaxies with observed $O_{32}\leq5$ (blue circles) and $O_{32}>5$ (red squares). (a) The 1,514 galaxies with detected \oii\ and usable \hb\ and \oiii\ fits. (b) The subset of 384 with measured Balmer decrements and usable sulfur spectra. The middle ratio uses \oiii\ $\lambda5007$ alone, whereas $R_{23}\equiv[F(\mathrm{[O\,II]}\,\lambda\lambda3726,3729)+F(\mathrm{[O\,III]}\,\lambda\lambda4959,5007)]/F(\mathrm{H}\beta)$ includes both doublets.}
\label{fig:bridge}
\end{figure*}

Do galaxies with high \ox\ also have weak \sulfurii\ relative to \ha? We first separate the contributions of \oii\ and \oiii\ to the change in \ox. Of the 1,532 galaxies with \oii\ detections, 144 have observed $O_{32}>5$. Figure~\ref{fig:bridge} shows \oii/\hb, \oiii\ $\lambda5007$/\hb, and $R_{23}$, the ratio of the combined flux of both oxygen doublets to the \hb\ flux. We sum the fluxes within each group before taking the ratios.

We use observed \ox\ in both panels to avoid propagating systematic uncertainties in the \ha/\hb\ dust correction into the selection. This also allows us to include galaxies without measured Balmer decrements in Figure~\ref{fig:bridge}a.

Among the 1,514 galaxies with usable profiles for the \oii\ doublet, \hb, and the \oiii\ doublet (Figure~\ref{fig:bridge}a), \oii/\hb\ decreases from 2.74 to 1.16 between the two groups, while \oiii\ $\lambda5007$/\hb\ increases from 3.91 to 5.82. We see both changes in the 384 galaxies used for the sulfur comparison (Figure~\ref{fig:bridge}b). Here \oii/\hb\ falls from 2.13 to 1.04 and \oiii\ $\lambda5007$/\hb\ rises from 3.19 to 5.26. In both samples the increase in the summed \oiii\ doublet flux relative to \hb\ outweighs the decrease in \oii/\hb. Thus, $R_{23}$ rises from 7.96 to 8.94 in panel (a) and from 6.39 to 8.07 in panel (b).

The fractional change, however, is larger for \oii. From the low- to the high-\ox\ group in Figure~\ref{fig:bridge}b, \oii/\hb\ decreases by $0.313^{+0.019}_{-0.020}$~dex, while \oiii\ $\lambda5007$/\hb\ increases by $0.217\pm0.016$~dex. These changes reinforce each other in \ox\ but partly cancel in $R_{23}$. Using the same 5,000 tile resamples for both groups, we find $\Delta\log O_{32}=0.530\pm0.020$ and $\Delta\log R_{23}=0.101^{+0.015}_{-0.014}$. We again use observed fluxes because correcting individual galaxies for internal attenuation can substantially change their relative weights in the sums. In KBSS-MOSFIRE, \citet{strom18} found that \ox\ closely traces the inferred ionization parameter but found no strong anticorrelation between this parameter and oxygen abundance. We therefore caution against inferring a metallicity difference from \ox\ alone. Since \oii\ enters our selection, we next ask whether \sulfurii/\ha, a low-ionization line ratio that does not enter \ox, also decreases.

\subsection{The Composite Spectra}

\begin{figure*}[!t]
\centering
\includegraphics[width=.82\textwidth]{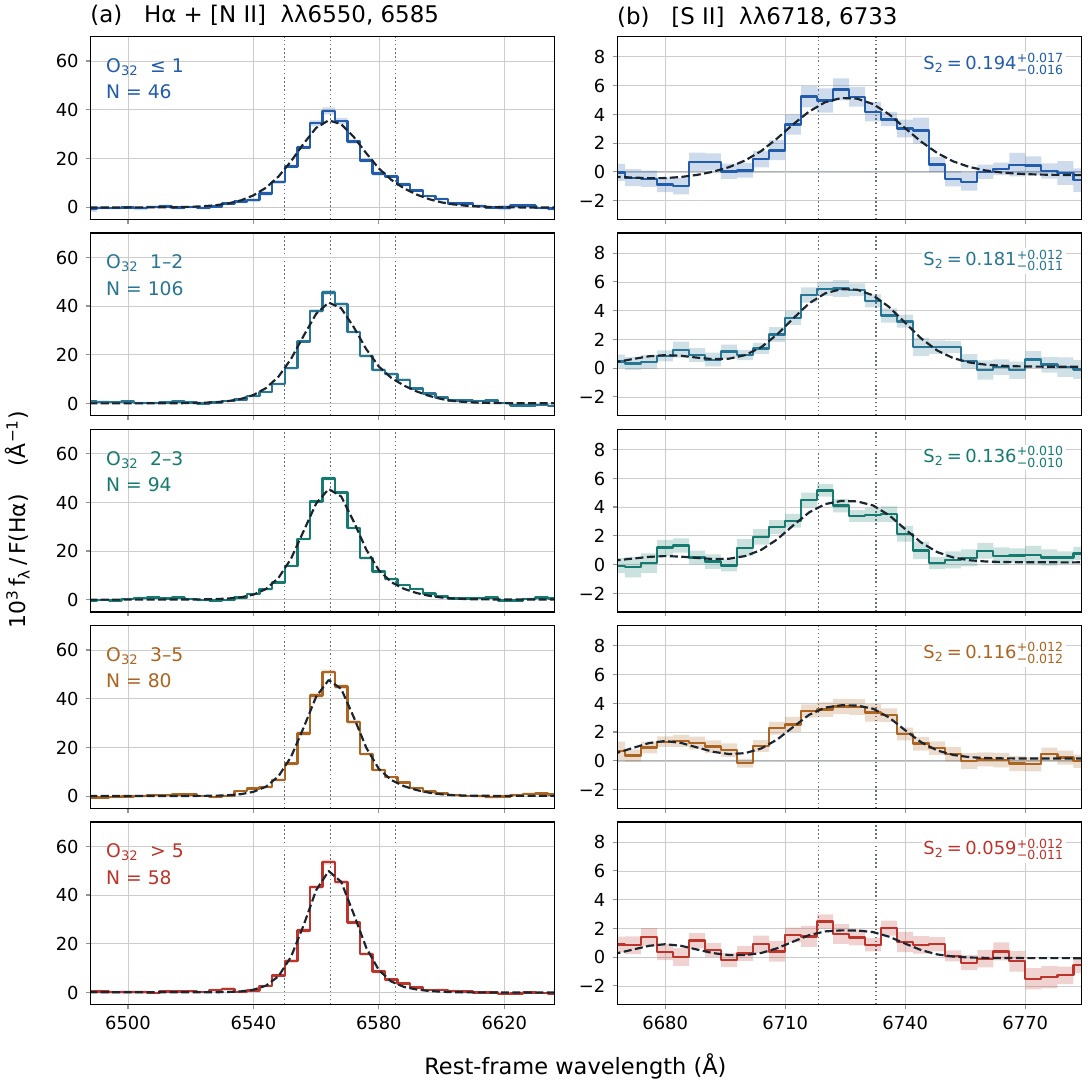}
\caption{Mean \ha-normalized G150 spectra of 384 galaxies in five bins of observed \ox. Dotted lines mark the rest-frame vacuum wavelengths of (a) \ha\ and the two [N\,{\sc ii}] lines flanking it and (b) the \sulfurii\ doublet. Panel (b) uses an expanded vertical scale. Steps show the mean spectra, dashed curves the fits, and shading the $1\sigma$ uncertainties in the normalized flux density.}
\label{fig:sulfurstack}
\end{figure*}

Only 11 of the 58 galaxies with $O_{32}>5$ in Figure~\ref{fig:bridge}b have individual \sulfurii\ detections above $3\sigma$. We therefore compare the mean spectra of all 384 galaxies in five bins of observed \ox\ (Figure~\ref{fig:sulfurstack}). Normalizing each spectrum by its \ha\ flux gives faint and bright galaxies equal weight.

The \ha\ blend in Figure~\ref{fig:sulfurstack}a is broader in the lowest \ox\ bin than in the highest, particularly on the red side. We integrated the spectra at offsets of 10--30~\AA\ on either side of \ha. The red wing exceeds the blue by $7.4^{+1.1}_{-1.2}\%$ of the \ha\ flux at $O_{32}\leq1$ and by $2.2^{+0.8}_{-0.8}\%$ at $O_{32}>5$. This asymmetry is consistent with stronger [N\,{\sc ii}] at low \ox. Subtracting the fitted [N\,{\sc ii}] doublet reduces the difference in rest-frame FWHM between these bins from $5.9^{+1.2}_{-1.0}$ to $5.0^{+1.0}_{-1.0}$~\AA.

In Figure~\ref{fig:sulfurstack}b, \sulfurii\ is weaker relative to \ha\ at high \ox. We measure $S_2=0.059^{+0.012}_{-0.011}$ for the 58 galaxies with $O_{32}>5$ and $0.153^{+0.006}_{-0.006}$ for the 326 galaxies with $O_{32}\leq5$. We define $\Delta S_2$ as the linear ratio in the higher-\ox\ composite minus that in the lower-\ox\ composite. For all 384 galaxies at $1.14<z<1.81$, we find $\Delta S_2=-0.094^{+0.014}_{-0.013}$.

As a check, we repeated the comparison at $1.25\leq z\leq1.60$, where \oii\ falls below the G150 bandpass and the lines from \hb\ through \sulfurii\ lie well within it. For the 29 high-\ox\ and 183 comparison galaxies in this interval, we find $\Delta S_2=-0.074^{+0.020}_{-0.018}$.

\subsection{Sulfur Emission at High \texorpdfstring{$O_{32}$}{O32}}\label{sec:matches}

\begin{figure*}[!t]
\centering
\includegraphics[width=.96\textwidth]{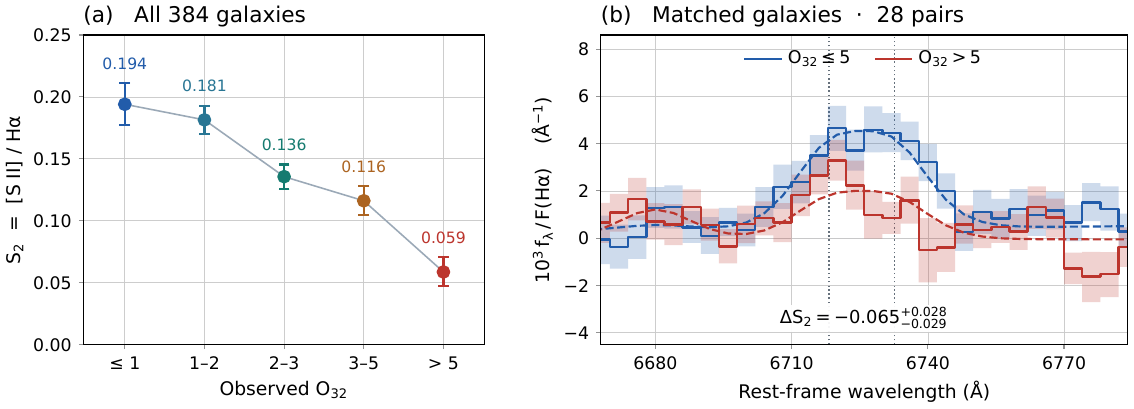}
\caption{(a) Composite $S_2$ (\sulfurii/\ha) in the five \ox\ bins of Figure~\ref{fig:sulfurstack}. (b) Mean \ha-normalized spectra for 28 pairs matched in stellar mass, redshift, and $R_3$. Each pair contributes one galaxy to the red composite ($O_{32}>5$) and one to the blue composite ($O_{32}\leq5$). Steps show the spectra, dashed curves the fits, and dotted lines the \sulfurii\ wavelengths. Shading gives pointwise $1\sigma$ intervals from resampling the fixed pairs. For $\Delta S_2$ (red minus blue), we repeated the matching in each tile resample.}
\label{fig:sulfurcontrol}
\end{figure*}

Figure~\ref{fig:sulfurcontrol}a shows similar $S_2$ in the first two bins (0.194 and 0.181). In the next three bins, $S_2$ decreases from 0.136 to 0.116 and then to 0.059. Although our choice of $O_{32}=5$ is arbitrary, the decrease in $S_2$ at high \ox\ persists when we change this threshold. For the same 384 galaxies, we find $\Delta S_2=-0.074\pm0.011$, $-0.091^{+0.013}_{-0.012}$, and $-0.103\pm0.014$ for thresholds of 3, 4, and 6, respectively.

To check whether dust attenuation affects this result, we regrouped the same galaxies by dust-corrected \ox\ (Section~\ref{sec:sed}) and repeated the stacking. The number of galaxies with $O_{32}>5$ decreases from 58 to 46, but we still find $\Delta S_2=-0.100\pm0.016$. For both observed and dust-corrected \ox, the $1\sigma$ intervals for $\Delta S_2$ lie below zero at all four thresholds ($O_{32}=3$, 4, 5, and 6). Among the 212 galaxies at $1.25\leq z\leq1.60$, the correction reduces the number with $O_{32}>5$ from 29 to 24, but the high-to-low $S_2$ ratio changes little, from $0.49^{+0.12}_{-0.11}$ to $0.45^{+0.15}_{-0.13}$.

We also tested whether a relative flux offset between the dispersers could account for the trend. We again find lower $S_2$ at higher \ox\ when we measure both oxygen doublets with P127 (Appendix~\ref{app:samemode}).

This trend agrees with the MOSDEF results at $z\sim2.3$, where \citet{runco21} found that galaxies with lower [N\,{\sc ii}]/\ha\ have lower $S_2$ and higher dust-corrected \ox. In nearby galaxies, \citet[][Figure~3]{wang21} found a weak anticorrelation between \oiii/\oii\ and the residual in $\log S_2$ at a given $R_3\equiv\log_{10}[F(\mathrm{[O\,III]}\,\lambda5007)/F(\mathrm{H}\beta)]$.

Figure~\ref{fig:sulfurcontrol}b compares the spectra after matching in stellar mass, redshift, and $R_3$. For the 28 pairs, the median \ox\ is 6.70 in the high-\ox\ group and 3.15 in the comparison group. We measure $S_2=0.0629^{+0.0225}_{-0.0130}$ and $0.1283^{+0.0277}_{-0.0180}$, respectively, giving $\Delta S_2=-0.065^{+0.028}_{-0.029}$. However, when we also matched the galaxies in observed \ha\ luminosity (within 0.20~dex), we obtained 20 pairs and found $\Delta S_2=-0.002^{+0.032}_{-0.036}$, consistent with zero. This additional criterion changes which galaxies enter the comparison. We therefore consider the evidence for a residual dependence of $S_2$ on \ox\ at fixed stellar mass, redshift, and $R_3$ tentative. A larger sample is needed to test this dependence over a common range of \ha\ luminosity.

\section{Summary and Discussion}\label{sec:discussion}

We combined Roman P127 and G150 spectra for 5,562 emission-line galaxies at $1.14<z<2.73$ in J269+65. For 4,060 galaxies, \oii\ $\lambda3726$ falls below the 1.01~\um\ G150 cutoff, so full coverage of the doublet requires P127. We measured \ox\ for 1,532 galaxies with \oii\ S/N $>3$ and retained signed \oii\ fluxes in comparisons without this cut. Our main results are as follows.

\begin{itemize}
\item We confirm that dust-corrected \ox\ increases toward lower stellar mass and larger emission-line EW. At fixed stellar mass, we find little evidence for a correlation with the specific SFR inferred from our SED fits. The trends with \ew, $W_{\mathrm{H}\beta}$, and $W_{\mathrm{H}\alpha}$ persist when we include weak \oii.
\item Among the galaxies with usable \hb\ fits, the group with observed $O_{32}>5$ has both stronger \oiii\ $\lambda5007$ and weaker \oii\ relative to \hb. In the 384 galaxies with detected \oii, measured Balmer decrements, and usable sulfur spectra, \oii/\hb\ falls from 2.13 at $O_{32}\leq5$ to 1.04 at $O_{32}>5$ (Figure~\ref{fig:bridge}b).
\item In the sulfur sample (median $z=1.48$), the 58 galaxies with $O_{32}>5$ have a composite \sulfurii/\ha\ ratio of $0.059^{+0.012}_{-0.011}$, compared with $0.153^{+0.006}_{-0.006}$ for the 326 galaxies with $O_{32}\leq5$. We find $\Delta S_2=-0.065^{+0.028}_{-0.029}$ for the 28 pairs matched in stellar mass, redshift, and $R_3$, while the difference is consistent with zero for the 20 pairs also matched in \ha\ luminosity (Section~\ref{sec:matches}).

\end{itemize}

The lower-mass WISP composite at $1.27<z<1.45$ has higher dust-corrected \ox\ and lower $S_2$ than the higher-mass composite \citep[][Table~15]{battisti24}. MOSDEF shows a similar trend at $z\sim2.3$ \citep{runco21}. In JADES, $S_2$ and $R_3$ vary in opposite directions across stellar mass bins at $1.4<z<2.7$ \citep{clarke26}. In CLEAR, stronger \oiii\ at higher inferred ionization parameter is accompanied by little change in \sulfurii\ at similar mass and abundance \citep{papovich22}.

Combining the P127 and G150 spectra, we directly compare $S_2$ in five bins of observed \ox\ at $1.14<z<1.81$. Of the 384 galaxies in our sulfur sample, 333 require P127 for full coverage of the \oii\ doublet, including all 212 at $1.25\leq z\leq1.60$. In this redshift range, we detect \sulfurii\ at $>3\sigma$ in only four of the 29 galaxies with $O_{32}>5$. By stacking the G150 spectra of all 29 galaxies, we find that their \sulfurii/\ha\ ratio is $0.49^{+0.12}_{-0.11}$ times that of the 183 galaxies with $O_{32}\leq5$.

The lower \oii/\hb\ and \sulfurii/\ha\ ratios in our high-\ox\ galaxies may partly reflect a smaller contribution from diffuse ionized gas, which enhances both ratios at low \ha\ surface brightness \citep{sanders17,zhang17,shapley19}. The extent of the low-ionization zones in H\,{\sc ii} regions can also affect both ratios \citep{ramambason20}. Profile weighting may suppress extended emission \citep{nel16}. Our integrated spectra cannot separate these effects or constrain Lyman continuum escape \citep{wang19,wang21}.

With a larger Roman sample, we can examine how the difference in \sulfurii/\ha\ varies with extraction aperture at fixed \ha\ surface brightness. We can also measure weak nebular lines by stacking spectra in narrow bins of stellar mass, redshift, and \ox. Roman can thus extend to cosmic noon the statistical studies of the ionized interstellar medium that the SDSS enabled for nearby galaxies.

\begin{acknowledgments}
This work is based in part on observations made with the NASA Nancy Grace Roman Space Telescope. Roman is supported by NASA's Science Mission Directorate. The data were obtained from the Mikulski Archive for Space Telescopes at the Space Telescope Science Institute (STScI). The Association of Universities for Research in Astronomy, Inc. (AURA), operates STScI under NASA contract NAS5-26555 for Roman. These observations are part of the Roman Commissioning Program. The final spectra use PIDs 1012, 1015, 1028, 1033, 1034, and 1042. We also used PID 1048 in the initial search and PIDs 1096 and 1097 for imaging.

This research made use of services provided by the Roman Research Nexus. STScI develops, maintains, and supports this cloud-based science platform. AURA operates STScI under NASA contract 80GSFC190054 for Roman.

We also used Gaia astrometry \citep{gaia23,gaia26}, Euclid photometry and spectroscopy, Subaru imaging, and the DAWN JWST Archive \citep{dja,graaff,heintz,valentino}. We used the JWST NEXUS Early Data Release catalog (program 5105, \citealt{zhuang26}) to check the imaging selection. The DJA spectra in Figure~\ref{fig:ew} come from JWST programs 1180, 1181, 1286, and 3215 (JADES, \citealt{deu25,eis25}), 1914 (AURORA, \citealt{shap25}), 2478 \citep{top25}, 3543 (EXCELS, \citealt{carn24}), 4106, 4233 (RUBIES, \citealt{graaff}), 4762, and 9223. This research uses services and data provided by the Astro Data Lab, part of the Community Science and Data Center program at NSF NOIRLab.

We used OpenAI's ChatGPT and Codex to search the literature, develop and test data analysis and plotting code, and help draft and edit the manuscript. For the final revision, we used ChatGPT for \mbox{macOS} (v26.1218.102019, build 49173) and Codex CLI (v0.180.0-alpha.5.1, model ID \texttt{gpt-6.3-astra}). The authors reviewed all AI-generated material used in this work and take full responsibility for the paper.

This research used data obtained with the Dark Energy Spectroscopic Instrument (DESI) \citep{desi26}. Lawrence Berkeley National Laboratory manages the construction and operation of DESI. Support comes from the High Energy Physics program of the U.S. Department of Energy (DOE) Office of Science under contract DE--AC02--05CH11231 and from the National Energy Research Scientific Computing Center, a DOE Office of Science user facility operating under that contract.

We acknowledge additional support for DESI from the Division of Astronomical Sciences of the U.S. National Science Foundation (NSF) through award AST--0950945 to NSF NOIRLab, the UK Science and Technology Facilities Council, the Gordon and Betty Moore Foundation, the Heising-Simons Foundation, the French Alternative Energies and Atomic Energy Commission (CEA), Mexico's National Council of Humanities, Science and Technology (CONAHCYT), Spain's Ministry of Science and Innovation (MICINN), and the \href{https://www.desi.lbl.gov/collaborating-institutions/}{DESI member institutions}.

We join the DESI Collaboration in expressing gratitude for permission to observe at I'oligam Du'ag (Kitt Peak), a mountain of special significance to the Tohono O'odham Nation. The authors are responsible for the opinions, findings, conclusions, and recommendations expressed here. These may differ from the views of the NSF, DOE, and other \href{https://data.desi.lbl.gov/doc/acknowledgments/}{DESI funding agencies}.

This work was supported by the research grant of the Chungbuk National University in 2026.
I.J. acknowledges support from the Basic Science Research Program through the National Research Foundation of Korea (NRF) funded by the Ministry of Education (RS-2026-25565996).
I.J. also acknowledges support from the G-LAMP Program of the National Research Foundation of Korea (NRF) funded by the Ministry of Education (RS-2024-00445180). 
J.S. is supported by the National Research Foundation of Korea (NRF) grant funded by the Korean government (MSIT) (RS-2026-25488355) and by the Global-LAMP Program of the National Research Foundation of Korea (NRF) grant funded by the Ministry of Education (No. RS-2023-00301976). 

\end{acknowledgments}

\facilities{Roman (WFI), Gaia, Euclid, Subaru (HSC), Mayall (DESI), JWST (NIRCam, NIRSpec)}

\appendix
\section{Samples and Flux Comparisons}\label{app:cross}

\setcounter{table}{0}\renewcommand{\theHtable}{app.\arabic{table}}\renewcommand{\thetable}{A\arabic{table}}
\begin{table*}[!htbp]
\centering
\caption{Samples used in the Roman analysis\label{tab:samples}}
\footnotesize\setlength{\tabcolsep}{4pt}\renewcommand{\arraystretch}{1.12}
\begin{tabular*}{.99\textwidth}{@{\extracolsep{\fill}}llrr@{}}
\hline\hline
Analysis & Requirements & No \oii\ cut & \oii\ $>3\sigma$\\
\hline
Figure~\ref{fig:spec}a & Parent sample & 5,562 & 1,532\\
Figure~\ref{fig:sed}a & Reliable SED & 3,333 & 920\\
Section~\ref{sec:sed} & \ha\ and \hb\ line cuts & 923 & 421\\
Section~\ref{sec:sed} & Balmer decrement & 902 & 412\\
Figure~\ref{fig:sed}b--d & Reliable SED and Balmer decrement & 722 & 340\\
Figure~\ref{fig:ew}a & Balmer decrement and measured \ew\ & 606 & 292\\
Figure~\ref{fig:ew}b & Balmer decrement and measured $W_{\mathrm{H}\beta}$ & 590 & 290\\
Figure~\ref{fig:ew}c & Balmer decrement and measured $W_{\mathrm{H}\alpha}$ & 496 & 251\\

Figure~\ref{fig:bridge}a & Usable \oii, \oiii, and \hb\ profiles & 5,447 & 1,514\\
Figures~\ref{fig:bridge}b, \ref{fig:sulfurstack}, \ref{fig:sulfurcontrol}a, \ref{fig:samemode}a & Balmer decrement and usable sulfur region & 838 & 384\\
Section~\ref{sec:coadd} & Sulfur region, Balmer decrement, and reliable SED & 673 & 317\\
Figure~\ref{fig:sulfurcontrol}b & Matched galaxies (28 pairs) & \ldots & 56\\
\hline
\end{tabular*}
\par\smallskip
\begin{minipage}{.99\textwidth}\raggedright
\footnotesize \textit{Note.} Rows overlap and do not form a sequence of cumulative cuts. The last column gives the subset with \oii\ S/N $>3$. Figures~\ref{fig:bridge}--\ref{fig:sulfurcontrol} use only this subset. The matching in Figure~\ref{fig:sulfurcontrol}b was restricted to the 317 eligible \oii\ detections. The 28 pairs contain 56 distinct galaxies. Of the 4,017 galaxies with $1\sigma$ lower limits on observed \ox, 536 have limits above five (Section~\ref{sec:lines}).
\end{minipage}
\end{table*}

\setcounter{figure}{0}\renewcommand{\theHfigure}{app.\arabic{figure}}\renewcommand{\thefigure}{A\arabic{figure}}

\begin{figure*}[!ht]
\centering
\includegraphics[width=.94\textwidth]{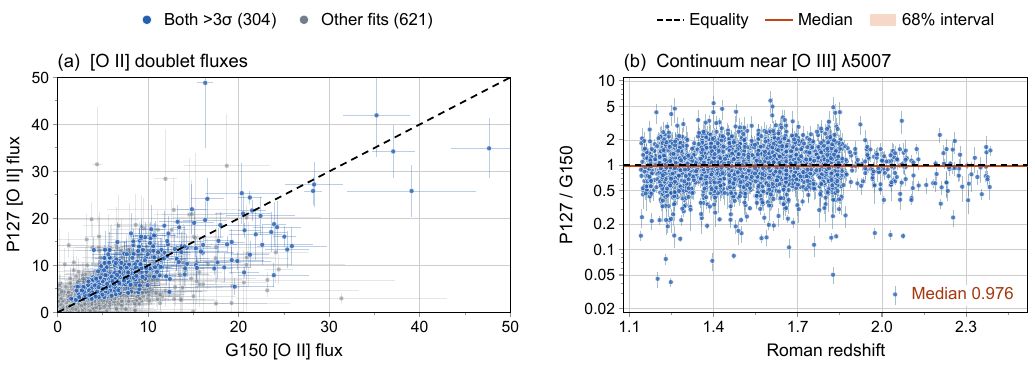}
\caption{P127 and G150 flux comparison. (a) Fitted \oii\ doublet fluxes in units of $10^{-17}$ erg s$^{-1}$ cm$^{-2}$. Blue points mark the 304 galaxies detected at $>3\sigma$ in both modes. (b) P127/G150 continuum flux density ratio near \oiii\ $\lambda5007$ for galaxies with continuum S/N $\geq3$ in both modes. The orange line and shading mark the median and its central 68\% interval from 5,000 tile resamples. Dashed lines mark equality. Bars show $1\sigma$ fitting errors at fixed photometric normalization.}
\label{fig:check}
\end{figure*}

\subsection{Relative Flux Calibration}\label{app:scale}

Our fiducial \ox\ combines P127 \oii\ with G150 \oiii. To test for a systematic offset between the two flux scales, we compared measurements of the same emission line and continuum in the wavelength range common to both dispersers.

In Figure~\ref{fig:check}a, the ratio of the weighted sums of the P127 and G150 \oii\ fluxes is $0.964^{+0.019}_{-0.017}$. We use all 1,062 signed flux pairs and weight both measurements of each galaxy by $1/(\sigma_{\rm P127}^2+\sigma_{\rm G150}^2)$. The two fluxes agree within their combined $1\sigma$ fitting error for 605 galaxies (57.0\%). For the 2,454 galaxies in Figure~\ref{fig:check}b, the median P127/G150 continuum flux density ratio around \oiii\ $\lambda5007$ is $0.976^{+0.010}_{-0.010}$. The two dispersers thus agree well on average for \oii\ and the continuum, with both ratios within 4\% of unity. The substantial scatter in individual \oii\ fluxes warrants further investigation. Nevertheless, in Appendix~\ref{app:samemode}, we show that the decrease in $S_2$ at high \ox\ (Section~\ref{sec:matches}) persists when we use P127 for both oxygen doublets.

\subsection{Comparison with DESI [O II] Fluxes}\label{app:desi}

As an external check on our P127 \oii\ fluxes, we compared them with measurements from the public DESI DR1 spectra. Of 2,478 Roman galaxies at $1.25\leq z\leq1.60$, 138 meet our DESI DR1 selection criteria. We require a unique galaxy counterpart within $0\farcs5$ in the SV3 dark-time program, \texttt{ZWARN}$=0$, $|z_{\rm G150}-z_{\rm DESI}|/(1+z_{\rm DESI})\leq0.005$, and a valid DESI \oii\ fit with S/N $\geq3$ \citep{desi26}. We converted DESI point-source fluxes to fiber fluxes \citep{guy23} and scaled them by the total-to-fiber $z$-band flux ratio \citep{dey19}, assuming that \oii\ follows the $z$-band light.

\begin{figure*}[!htbp]
\centering
\includegraphics[width=.44\textwidth]{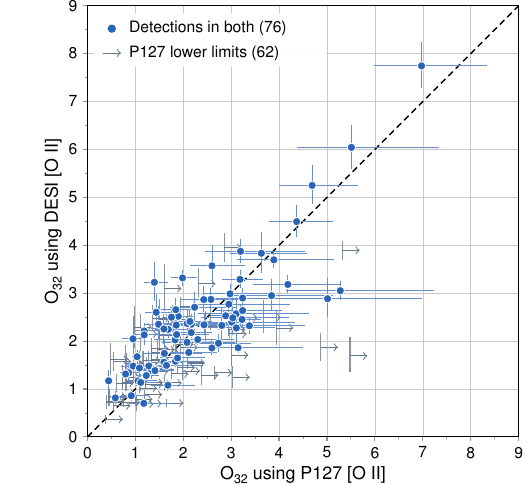}
\caption{Observed \ox\ for 138 galaxies at $1.25\leq z\leq1.60$. Both axes use the G150 \oiii\ doublet flux, with \oii\ from P127 (horizontal) or aperture-corrected DESI spectra (vertical). Blue circles mark \oii\ detections in both surveys. Arrows mark $1\sigma$ lower limits on Roman \ox. Bars show marginal $1\sigma$ intervals at fixed aperture correction.}
\label{fig:reach}
\end{figure*}

In Figure~\ref{fig:reach} we compare the two estimates of observed \ox\ by changing only the \oii\ flux and keeping the G150 \oiii\ flux fixed. For the 76 galaxies with \oii\ detected in both surveys, the median ratio of DESI-based to P127-based \ox\ is $1.039^{+0.057}_{-0.034}$ from 5,000 tile resamples. The two estimates thus agree to within 4\% in the median, although only 45 of the 76 \oii\ flux pairs agree within their combined $1\sigma$ errors at fixed aperture correction.

\subsection{Measuring Both Oxygen Doublets with P127}\label{app:samemode}

We refitted the P127 \hb\ and \oiii\ blend for all 384 galaxies, fixing \hb/\oiii\ $\lambda5007$ to the G150 value for each galaxy. We imposed no P127 \oiii\ detection threshold. Using P127 for both oxygen doublets removes a common flux scale from \ox\ but leaves any wavelength-dependent calibration errors.

\begin{figure*}[!htbp]
\centering
\includegraphics[width=.96\textwidth]{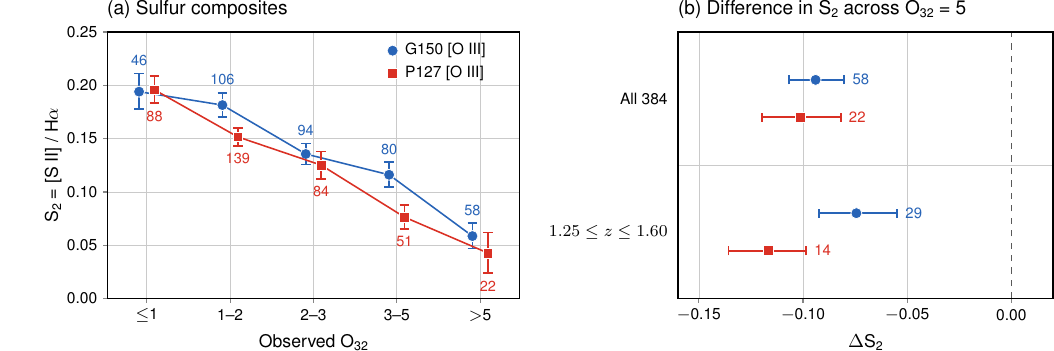}
\caption{(a) Composite $S_2$ versus observed \ox. We use P127 \oii\ and either G150 (blue circles) or P127 (red squares) \oiii. Numbers give the bin counts. (b) $\Delta S_2$ ($O_{32}>5$ minus $O_{32}\leq5$) for all 384 galaxies and the 212 at $1.25\leq z\leq1.60$. Numbers give the high-\ox\ counts. Bars show $1\sigma$ intervals from 5,000 tile resamples.}
\label{fig:samemode}
\end{figure*}

The median of the individual P127/G150 \oiii\ flux ratios is $0.731^{+0.012}_{-0.011}$ from 5,000 tile resamples. The number with $O_{32}>5$ drops from 58 to 22, with 19 in common (Figure~\ref{fig:samemode}a). For the same 384 galaxies, $\Delta S_2$ changes by only $-0.007\pm0.017$ (Figure~\ref{fig:samemode}b). At $1.25\leq z\leq1.60$, the high-\ox\ sample decreases from 29 to 14 galaxies and the high-to-low $S_2$ ratio changes from $0.49^{+0.12}_{-0.11}$ to $0.19\pm0.12$.

We additionally selected the 58 galaxies with the highest P127-based \ox\ to keep the sample size fixed. Of these, 45 are in our fiducial high-\ox\ sample. We find $\Delta S_2=-0.096\pm0.012$, consistent with $-0.094^{+0.014}_{-0.013}$ for the fiducial selection. Thus, although its amplitude at $z\sim1.5$ depends on the sample selection, the decline in $S_2$ persists regardless of whether we measure \oiii\ with P127 or G150.

\begingroup\setlength{\bibsep}{0pt}\endgroup
\end{document}